\documentclass[aps,prb,twocolumn,showpacs,amsmath,amssymb,floatfix,superscriptaddress,reprint,nofootinbib,longbibliography]{revtex4-2}
\usepackage[utf8]{inputenc}
\usepackage{natbib}
\usepackage{graphicx}
\usepackage{xcolor}
\usepackage{mathrsfs}
\usepackage[colorlinks=true,citecolor=blue]{hyperref}

\usepackage{subfigure,overpic}
\usepackage{comment} 
\usepackage{dsfont}

\def \beq {\begin{equation}}
\def \edq {\end{equation}}
\def \bes {\begin{subequations}}
\def \eds {\end{subequations}}
\def \beqn {\begin{equation*}}
\def \edqn {\end{equation*}}

\def \det {\text{det}}

\begin{document}
\title{Phase-coherent spin and charge thermoelectric transport in a ring with inhomogeneous Rashba coupling}
\author{Sergio Arias}
\affiliation{Department of Mathematics, Universidad Carlos III de Madrid, E-28911 Legan\'es, Spain}
\affiliation{Institut de F\'{\i}sica Interdisciplin\`aria i Sistemes Complexos
IFISC (CSIC-UIB), E-07122 Palma de Mallorca, Spain}
\affiliation{Institute of Theoretical Physics, Jagiellonian University, PL-30-348 Kraków, Poland}
\author{Diego Garc\'{\i}a}
\affiliation{Institut de F\'{\i}sica Interdisciplin\`aria i Sistemes Complexos
IFISC (CSIC-UIB), E-07122 Palma de Mallorca, Spain}
\affiliation{Physics Department, Lund University, SE-22100 Lund, Sweden}
\author{Rosa L\'opez}
\affiliation{Institut de F\'{\i}sica Interdisciplin\`aria i Sistemes Complexos
IFISC (CSIC-UIB), E-07122 Palma de Mallorca, Spain}
\author{Michael Moskalets}
\affiliation{Institut de F\'{\i}sica Interdisciplin\`aria i Sistemes Complexos
IFISC (CSIC-UIB), E-07122 Palma de Mallorca, Spain}
\affiliation{Department of Metal and Semiconductor Physics, NTU ``Kharkiv Polytechnic Institute'', 61002 Kharkiv, Ukraine}
\author{Diego Frustaglia}
\affiliation{Departamento de F\'{\i}sica Aplicada II, Universidad de Sevilla, E-41012 Sevilla, Spain}

\begin{abstract}
An electron spin that traverses a loop acquires a phase with a dynamical and a geometric component. We show how this decomposition shapes the spin and charge thermoelectric response of an Aharonov-Bohm ring in which Rashba spin-orbit coupling acts on only one of two unequal arms. The abrupt change of the spin-orbit field at the junctions makes the spin phase a bounded, oscillating function of the coupling, and in transport this phase acts as a magnetic flux of opposite sign for the two spin species. We prove that the dynamical phase is a logarithmic derivative of the spin phase with respect to the coupling. Where the phase is purely geometric, the conductance and thermopower become insensitive to the Rashba coupling while the spin Seebeck coefficient remains tunable. The length difference between the arms selects couplings at which spin is conserved, and there the ring acts as a flux-controlled spin filter. For a semiconductor ring at about 100~mK we find spin Seebeck coefficients of several hundred $\mu$V/K and spin polarizations above 90\%.
\end{abstract}

\maketitle

\section{Introduction}
Thermoelectric conversion at the nanoscale has received much attention in recent
years~\cite{Whitney,Giazotto,ReviewThermoelectricity,Benenti2017}, driven by the question of whether quantum effects can
improve the efficiency and the power of small heat engines~\cite{Houten,Whitney2,MahanSofo1996}. A thermoelectric response requires a
transmission that differs for electrons above and below the Fermi level, and in a phase-coherent conductor this
difference can be controlled by interference. The Aharonov-Bohm (AB) effect~\cite{Aharanov} is the paradigm of such
control. In a ring the magnetic flux shifts the interference pattern and thereby tunes the thermopower, which makes AB
interferometers natural building blocks for coherent heat engines~\cite{HoferSothmann2015,geraldine}. The flux also breaks
time-reversal symmetry, which opens further possibilities for improvements of the efficiency and power~\cite{BenentiSaitoCasati2011,SaitoBenenti2011}.

\begin{figure}[t]
\centering{\small\textbf{(a)}}\hfill\null\par
\includegraphics[width=\linewidth]{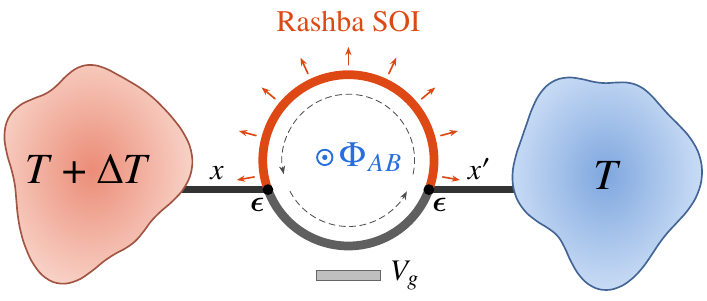}\par\smallskip
{\small\textbf{(b)}}\hfill\null\par
\includegraphics[width=\linewidth]{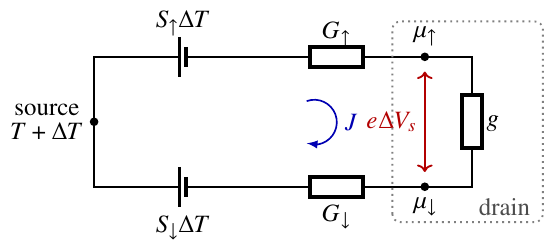}
\caption{(a) Inhomogeneous
Aharonov-Bohm-Casher ring. The upper arm, of angular extent $\pi+\theta$, has Rashba spin-orbit coupling, and the lower arm,
of extent $\pi-\theta$, has none and can be gated ($V_g$). Both arms are described by the polar angle $\phi$, measured anticlockwise from the right junction, so that the upper arm
covers $\phi\in[0,\pi+\theta]$ and the lower arm $\phi\in[\pi+\theta,2\pi]$. The ring
encloses a flux $\Phi_{AB}$ and is coupled to the leads through T junctions of transparency $\epsilon$. The left reservoir is
hotter by $\Delta T$. (b) Equivalent circuit for the spin voltage. Each spin channel of the ring is a thermocouple
($S_\sigma\Delta T$ in series with $G_\sigma$) between the unpolarized source and the spin electrochemical potential $\mu_\sigma$ of the drain.
Spin-flip reflection ($g$) connects the two spin species of the drain, and the loop
current $J$ sets the spin accumulation $e\Delta V_s=\mu_\uparrow-\mu_\downarrow$.}
\label{fig:coordinates}
\end{figure}

Electrons also carry spin, and spin caloritronics~\cite{BauerSaitohVanWees2012,Zutic2004} studies how heat generates and
moves spin currents and spin accumulations. Its best known phenomena are the spin Seebeck effect~\cite{SpinSeebeck} and the
spin Peltier effect~\cite{Flipse2014}. In phase-coherent semiconductor devices the natural way to act on the spin is the
Rashba spin-orbit interaction~\cite{BychkovRashba,Rashba,BerciouxLucignano2015}, whose strength can be tuned with a gate
voltage~\cite{Nitta1997,DattaDas,Koo2009}. In a ring the Rashba field rotates with the direction of motion, and an electron that
goes around the loop acquires a spin-dependent Aharonov-Casher (AC) phase~\cite{AharonovCasher,Richter2012}. The AC effect
modulates the conductance of ring interferometers as a function of the gate
voltage~\cite{AronovLyandaGeller1993,QianSu1994,NittaAPL1999,FrustagliaRichter2004,spinor}, and it has been observed in semiconductor rings and ring
arrays~\cite{Konig2006,Bergsten2006,Nagasawa2012}.

The AC phase has a rich internal structure. As for any cyclic quantum evolution~\cite{AharonovAnandan}, it splits into a
dynamical part, the time integral of the spin energy in the effective field, and a geometric part, fixed by the path of
the spin on the Bloch sphere. In the adiabatic limit the latter becomes Berry's phase~\cite{Berry1984,Stern1992}, and the geometric
spin phase has been identified and controlled in InGaAs rings~\cite{Nagasawa2012,Nagasawa2013,FrustagliaNitta2020}. The
picture changes when the spin-orbit field is discontinuous. In Rashba polygons the abrupt change of field direction at the
vertices makes the spin dynamics strongly nonadiabatic~\cite{BerciouxFrustagliaGovernale2005,RodriguezFrustaglia2021}. The
total spin phase then becomes a bounded, nonmonotonic function of the coupling, the dynamical and geometric parts oscillate
in counterphase, and points where the phase is purely geometric leave plateaus in the conductance~\cite{RodriguezFrustaglia2021}.
The topology of the spin texture can also be read from the conductance~\cite{Saarikoski2015,Hijano2023,Wang2019}. It is natural to ask
whether the two components of the spin phase also govern the thermoelectric response, and in particular its spin part.
Thermoelectric and thermospin effects have been studied in quantum dots with ferromagnetic leads~\cite{Dubi2009}, in rings with embedded quantum dots~\cite{LuKeZhang2011}, with
homogeneous Rashba and Dresselhaus coupling~\cite{Liu2016}, and coupled to cavity photons~\cite{Abdullah2017}, and a
companion work showed that an inhomogeneous Rashba coupling enhances the charge figure of merit of the ring studied
here~\cite{GarciaAriasLopez2025}. None of these works relates the thermoelectric response to the geometric and dynamical
spin phases.

In this paper, we establish this connection for the ring depicted in Fig.~\ref{fig:coordinates}, where only one arm carries Rashba coupling~\cite{nonreciprocal,FrustagliaHentschelRichter2001} to greatly enhance the nonadiabatic effect of the spin phases that occurs at the frontier between the Rashba-free and Rashba parts. The two junctions act effectively as the vertices of a Rashba polygon, where the spin-orbit field changes abruptly, while along the arm without Rashba coupling the spin keeps its direction. The spin evolution within the Rashba arm is described by a single spin phase denoted by $\Theta$, which enters the transmission as a magnetic flux of opposite sign for the two spin species. Our central result is an exact identity, derived from the Hellmann-Feynman theorem for quasienergies~\cite{Sambe1973,Reynoso2017}, demonstrating that the dynamical phase is a logarithmic derivative of $\Theta$ with respect to the Rashba coupling (see below). 

Consequently, in regimes where the phase is purely geometric, the charge conductance and the thermopower do not change to first order when the Rashba coupling is varied, whereas the spin Seebeck coefficient still varies strongly. Importantly, the Rashba gate can therefore tune the spin response at a fixed charge response. A second finding is specific to the inhomogeneous ring. The Rashba field rotates the spin of an electron that crosses the arm, so an electron that enters with spin up can in general leave with spin down. At a discrete set of Rashba strengths, however, a spin that enters the arm pointing perpendicular to the ring leaves it with the same orientation, and the arm does not flip the spin. These coupling strengths depend on the length difference between the two arms. The geometric asymmetry can therefore bring a ring with a given Rashba strength onto one of these spin-conserving points, where the device becomes a flux-controlled spin filter and the spin Seebeck coefficient is maximized. 

The paper is organized as follows. In Sec.~\ref{sec:isolated} we introduce the inhomogeneous ring and its Hamiltonian, and
we describe the spin evolution in the Rashba arm and the two components of its spin phase. In Sec.~\ref{sec:twoterminal} we
connect the ring to two reservoirs and obtain the spin-resolved transmission. Section~\ref{sec:linear} presents the charge
and spin thermoelectric coefficients in the linear regime, and Sec.~\ref{sec:results} illustrates the results for a
realistic InGaAs ring. We summarize in Sec.~\ref{sec:conclusions}. The appendices contain the derivations and the role of the
geometric asymmetry.

\section{Inhomogeneous Aharonov-Bohm-Casher ring}
\label{sec:isolated}
The system of interest is the one-dimensional ring of Fig.~\ref{fig:coordinates}, of radius $b$, pierced by a magnetic
flux $\Phi_{AB}$. Its upper arm, of length $L_1=b(\pi+\theta)$, is covered by a gate that creates a Rashba spin-orbit
field, while the lower arm, of length $L_2=b(\pi-\theta)$, is free of it and feels only the flux and the potential $eV_g$ of
a side gate. The asymmetry angle is
\begin{equation}
\theta=\pi\,\frac{L_1-L_2}{L_1+L_2}.
\label{eq:theta}
\end{equation}
We describe both arms with the polar angle $\phi$, which vanishes at the right junction and increases anticlockwise, so the
upper arm covers $\phi\in[0,\pi+\theta]$ and the lower arm $\phi\in[\pi+\theta,2\pi]$.
In the Rashba arm the electrons are described by the Hamiltonian~\cite{hamiltonian,spinor,FrustagliaRichter2004}
\begin{equation}
\hat H_{so}=\hbar\Omega\left[\left(-i\partial_\phi+\frac{\Phi_{AB}}{\Phi_0}+\frac{Q_{so}}{2}\,\sigma_r\right)^2-\frac{Q_{so}^2}{4}\right] ,
\label{eq:Hamiltonian}
\end{equation}
where $\hbar\Omega=\hbar^2/(2m b^2)$ is the orbital energy scale, $\sigma_r=\cos\phi\,\sigma_x+\sin\phi\,\sigma_y$ is the radial
spin operator (with $\sigma_{x,y,z}$ are the $2\times2$ Pauli matrices) and $\Phi_0=hc/e$ the flux quantum. The dimensionless Rashba strength is $Q_{so}=\alpha/(\hbar b\,\Omega)$, with
$\alpha$ the Rashba coupling constant. Expanding the square gives, besides the kinetic term and the Rashba term linear in $\alpha$, the constant $Q_{so}^2/4$, which
the last term of Eq.~(\ref{eq:Hamiltonian}) removes, so that $\hat H_{so}$ is the usual Rashba Hamiltonian of a
ring~\cite{hamiltonian}. In the lower arm $Q_{so}=0$.

The two spin species of Eq.~(\ref{eq:Hamiltonian}) acquire different AC phase factors $e^{i\eta\phi}$ and $e^{-i(\eta+1)\phi}$ as they propagate along the Rashba arm, with
\begin{equation}
\eta=\frac12\left(\sqrt{1+Q_{so}^2}-1\right),
\label{eq:eta}
\end{equation}
a monotonic function of $Q_{so}$ that we use in the rest of the paper to quantify the Rashba strength. In a homogeneous ring they would accumulate the AC phases $2\pi\eta$ and $-2\pi(\eta+1)$ per full turn. The corresponding local spin states are
\begin{equation}
|u^{(1)}_{\phi}\rangle=\begin{pmatrix}\cos\frac{\xi}{2}\\ -\sin\frac{\xi}{2}\,e^{i\phi}\end{pmatrix},\qquad
|u^{(2)}_{\phi}\rangle=\begin{pmatrix}\sin\frac{\xi}{2}\\ \cos\frac{\xi}{2}\,e^{i\phi}\end{pmatrix},
\label{eq:RashbaSpinors}
\end{equation}
where the tilt angle $\xi$ of the spin relative to the $z$ axis is given by $\tan\xi=Q_{so}$. At weak coupling, the spins point along the $\pm z$ directions, whereas at strong coupling, they align with the in-plane radial field. In a homogeneous ring, the spin texture remains smooth, and the AC phase grows monotonically with the coupling.

Additionally we need to account for the kinetic phases when electrons propagate in the ring. 
By linearizing the dispersion around the Fermi energy $E_F$, an electron picks up in the two arms the kinetic phases
\begin{subequations}
\label{eq:kinetic}
\begin{align}
\chi_1(E)&=\Big[\tilde k_F+\frac{E-E_F}{\hbar v_F}\Big]L_1,\\
\chi_2(E)&=\Big[\tilde k_F+\frac{E-E_F}{\hbar v_F}\Big]L_2-2\pi\,\nu_g ,
\end{align}
\end{subequations}
where $\tilde k_F$ is the Fermi wave number, tunable through the electron density, $v_F$ the Fermi velocity and
$2\pi\nu_g=eV_gL_2/(\hbar v_F)$ the phase imposed by the gate. In the Rashba arm the band bottom lies lower by
$\hbar\Omega Q_{so}^2/4=m\alpha^2/2\hbar^2$, which increases the kinetic wave number at a given energy and shifts $\chi_1$ by
about $Q_{so}^2(\pi+\theta)/8k_Fb$, with $k_F=mv_F/\hbar$. This shift is of second order in $\alpha$ and small for the couplings we consider. Since
the Rashba gate also changes the electron density, we take the kinetic phases $\chi_{1,2}$ as fixed when the Rashba strength
is varied, which in a device amounts to compensating the density with the gates. The two arms also carry the AB phases
$\varphi_{1,2}=(\Phi_{AB}/\Phi_0)(\pi\pm\theta)$, whose sign follows the sense of circulation. Kinetic and AB phases are the same
for both spins, so the whole spin physics of the device takes place in the upper arm.

What distinguishes the two spin species in transport is therefore the evolution of the electron spin in the Rashba arm. We follow an electron that moves anticlockwise and enters the arm at the right junction, $\phi=0$. Each local spin state $\vert{}u^{(\mu)}_{0}\rangle$ evolves into $\vert{}u^{(\mu)}_{\phi}\rangle$ at a later point $\phi$ of the arm, multiplied by its local AC phase factor. Leaving aside the kinetic and AB phases, the spin is therefore rotated by
\begin{align}
\hat U_{so}(\phi)=\,e^{i\eta\phi}\,|u^{(1)}_{\phi}\rangle\langle u^{(1)}_{0}|
\,&+e^{-i(\eta+1)\phi}\,|u^{(2)}_{\phi}\rangle\langle u^{(2)}_{0}|.
\label{eq:Uso_phi}
\end{align}
Evaluating this operator at the left junction gives the spin evolution across the Rashba arm alone, $\hat U_{so} \equiv \hat U_{so}(\pi+\theta)$. An electron coming from the source on the left crosses the arm clockwise, and its spin is rotated by $\hat U_{so}^\dagger$. Equivalently, the spin precesses around the local radial field with $\phi$ acting as an effective time coordinate, governed by the generator equation
 \begin{equation}
i\,\partial_\phi\hat U_{so}(\phi)=\frac{Q_{so}}{2}\,\sigma_r(\phi)\,\hat U_{so}(\phi),
\label{eq:spin_eom}
\end{equation} 
Formulated this way, the dimensionless coupling $Q_{so}$ enters solely as an overall scaling factor (see Appendix~\ref{app:uso} for the explicit derivation). As an SU(2) rotation, the operator $\hat U_{so}$ of the Rashba arm possesses eigenvalues $e^{\pm i\Theta}$,
\begin{equation}
\hat U_{so}=e^{i\Theta}|\Theta_1\rangle\langle\Theta_1|+e^{-i\Theta}|\Theta_2\rangle\langle\Theta_2| .
\label{eq:Uso_spectral}
\end{equation}
The operator $\hat U_{so}$ describes only the passage through the Rashba arm. The spin evolution over one full anticlockwise
turn, starting and ending at the right junction, is the product of $\hat U_{so}$ and the evolution through the Rashba-free arm.
In that arm the spin does not rotate, so its evolution is the identity and
\begin{equation}
\hat U_{\rm loop}=\mathds{1}\,\hat U_{so}(\pi+\theta)=\hat U_{so}.
\label{eq:Uloop}
\end{equation}
The eigenvectors $\vert{}\Theta_{1,2}\rangle$ of $\hat U_{so}$ are therefore the cyclic spin states of the ring, the states that return to their initial orientation after the loop, up to a phase. A cyclic state leaves the Rashba arm with the spin direction it had on entering, crosses the Rashba-free arm without further rotation and closes the loop. The phase $\Theta$ accumulated in this cycle is the spin phase. Both $\Theta$ and $\vert{}\Theta_{1,2}\rangle$ possess closed analytical forms in terms of $\eta$ and $\theta$, detailed in Appendix~\ref{app:uso}.

\begin{figure}[t]
\centering
\includegraphics[width=\linewidth]{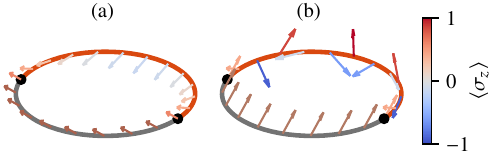}
\caption{Spin texture of the cyclic state along the ring for $\theta\simeq0.1\pi$. Arrows give the spin direction of
$\hat U_{so}(\phi)|\Theta\rangle$ in the Rashba arm (orange) and of $|\Theta\rangle$ in the Rashba-free arm (gray), and their
color gives $\langle\sigma_z\rangle$. Black dots mark the junctions. We show the cyclic state with $\langle\sigma_z\rangle\geq0$
at the junctions, and the other one has the opposite spin everywhere. (a) Weak coupling, $\eta=0.1$, where the spin stays
close to its initial direction. (b) Strong coupling, $\eta=3.5$, where the cyclic state lies far from the poles at the junctions.}
\label{fig:texture}
\end{figure}

\begin{figure}[t]
\centering
\includegraphics[width=\columnwidth]{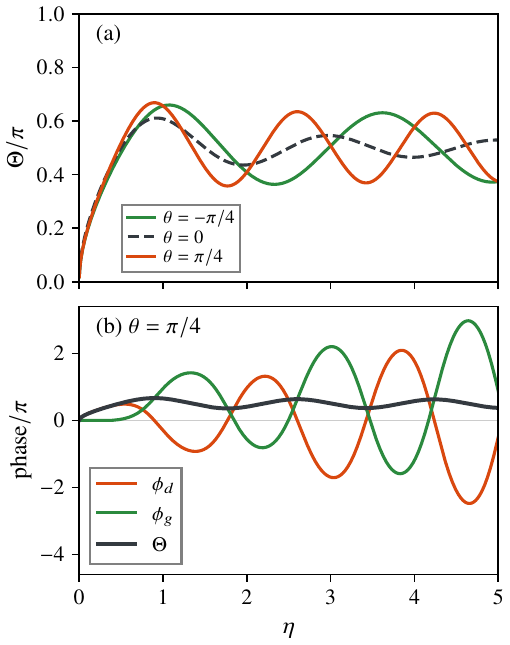}
\caption{Spin phases of the Rashba arm. (a) Spin phase $\Theta$ (branch $\Theta\in[0,\pi]$) versus $\eta$ for three
asymmetries. (b) Decomposition $\Theta=\phi_d+\phi_g$ for $\theta=\pi/4$. The dynamical and geometric phases oscillate in
counterphase with growing amplitude, while their sum stays bounded.}
\label{fig:spinphases}
\end{figure}

Figure~\ref{fig:texture} shows the cyclic states along the ring. As mentioned, in the Rashba-free arm the spin does not precess, so it
keeps a fixed direction. In the Rashba arm it precesses around the radial field and returns to its initial direction at the
opposite junction. For weak coupling, as shown in Fig.~\ref{fig:texture}(a), the spin hardly evolves along the Rashba arm. As
the coupling grows the precession covers a larger part of the Bloch sphere, and at the junctions the cyclic states generally
lie far from the poles, as in Fig.~\ref{fig:texture}(b). An electron injected from either lead with spin up is then a
superposition of the two cyclic states. These acquire the opposite phases $\pm\Theta$, so the electron can leave the ring
with its spin reversed. This is the origin of spin-flip transmission.

The spin phase $\Theta$ behaves very differently from the simple AC phase that an electron would acquire over an equivalent segment of a homogeneous ring. Rather than growing monotonically, $\Theta$ is a bounded, oscillating function of the coupling $\eta$, with a periodicity determined by the angular length of the Rashba arm, as shown in Fig.~\ref{fig:spinphases}(a). To understand this behavior, we decompose the total phase into its dynamical and geometric components~\cite{RodriguezFrustaglia2021,FrustagliaRichter2004,FrustagliaNitta2020},
\begin{equation}
\Theta=\phi_d+\phi_g .
\label{eq:decomp}
\end{equation}
Because the spin precession in Eq.~(\ref{eq:spin_eom}) is generated entirely by the Rashba term, the dynamical phase is simply the projection of the local Rashba field onto the instantaneous cyclic spin state, integrated along the arm:
\begin{equation}
\phi_d=-\frac{Q_{so}}{2}\int_0^{\pi+\theta}d\phi\,\langle\Theta_1(\phi)|\sigma_r|\Theta_1(\phi)\rangle ,
\label{eq:dynphase}
\end{equation}
with $\vert{}\Theta_1(\phi)\rangle=\hat U_{so}(\phi)\vert{}\Theta_1\rangle$, leaving the geometric phase as the remainder. Both components oscillate in counterphase with an amplitude that increases with the Rashba coupling, yet their sum remains strictly bounded below $\pi$, as illustrated in Fig.~\ref{fig:spinphases}(b). This bounding mechanism mirrors the one observed in Rashba polygons~\cite{RodriguezFrustaglia2021}.

The key property of the decomposition of Eq.~(\ref{eq:decomp}) follows directly from Eq.~(\ref{eq:spin_eom}). By interpreting $\phi$ as a time coordinate, $\Theta$ becomes the quasienergy of a periodic evolution governed by a generator proportional to $Q_{so}$. Applying the Hellmann-Feynman theorem for quasienergies~\cite{Sambe1973}, used for spin dynamics under topological driving in Ref.~\cite{Reynoso2017}, yields
\begin{equation}
Q_{so}\,\frac{\partial\Theta}{\partial Q_{so}}=\phi_d
\label{eq:identity}
\end{equation}
(see Appendix~\ref{app:dynphase} for the proof). The dynamical phase is thus a logarithmic derivative of the spin phase with respect to the Rashba coupling, $\phi_d=\partial\Theta/\partial\ln|Q_{so}|$. This relation holds for any coupling strength and does not require the spin to follow the spin-orbit field adiabatically. It states that the slope of $\Theta$ as a function of the coupling is fixed by $\phi_d$ alone. Where the dynamical phase vanishes, that is, where the spin phase is purely geometric, the slope vanishes and $\Theta$ is at a maximum or a minimum as a function of the coupling. Both $\phi_d$ and $\phi_g$ still change there, but their changes cancel in Eq.~(\ref{eq:decomp}). Since the slope of $\Theta$ vanishes there, a small change $\delta Q_{so}$ of the coupling changes $\Theta$ only by a term of order $\delta Q_{so}^2$. This can be checked in Fig.~\ref{fig:spinphases}(b), where the zeros of $\phi_d$ coincide with the extrema of $\Theta$. As we show below, this property controls the charge response of the ring.

\begin{figure}[t]
\centering
\includegraphics[width=\columnwidth]{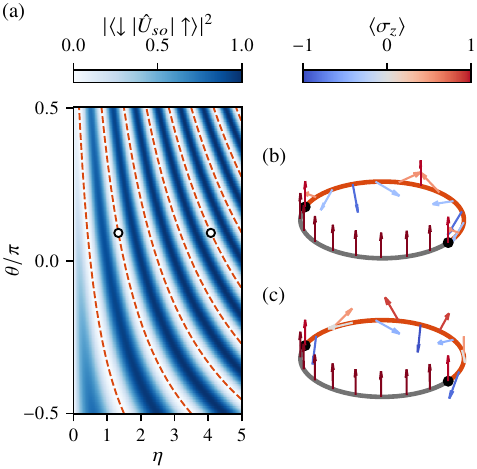}
\caption{Spin-conserving points. (a) Spin-flip probability $|\langle\downarrow|\hat U_{so}|\uparrow\rangle|^2$ of the Rashba arm
versus $\eta$ and $\theta$. Dashed lines mark the vertical-alignment (VA) condition, where the arm does
not flip the spin and the cyclic states are $|\!\uparrow\rangle$ and $|\!\downarrow\rangle$. Open circles mark the two VA points
of the reference ring ($\theta\simeq0.1\pi$) shown in (b) and (c). (b) Spin texture of the cyclic state at the VA point
$\eta=1.33$ ($j=2$), the reference point of the results. (c) The same at $\eta=4.08$ ($j=5$). Arrows and colors as in
Fig.~\ref{fig:texture}.}
\label{fig:va}
\end{figure}

The spin evolution exhibits a second family of special points where the arm strictly conserves the spin. The spin-flip amplitude of the arm, $\langle\downarrow\vert{}\hat U_{so}\vert{}\uparrow\rangle$, is proportional to $\sin[(\eta+\frac12)(\pi+\theta)]$ (see Appendix~\ref{app:uso}), and thus it vanishes when
\begin{equation}
(2\eta+1)(\pi+\theta)=2\pi j,\qquad j=1,2,\dots,
\label{eq:vertical}
\end{equation}
meaning that the AC phases of the two local spin states of Eq.~(\ref{eq:RashbaSpinors}) along the arm, $\eta(\pi+\theta)$ and $-(\eta+1)(\pi+\theta)$, differ by a multiple of $2\pi$. These points are marked by the dashed lines in Fig.~\ref{fig:va}(a). At these specific couplings, $\hat U_{so}$ becomes diagonal in the eigenbasis of $\sigma_z$, and the resulting cyclic states are exactly $\vert{}\!\uparrow\rangle$ and $\vert{}\!\downarrow\rangle$, as illustrated in Figs.~\ref{fig:va}(b) and \ref{fig:va}(c). Although establishing the $z$ axis as the quantization axis is a choice, it is a choice dictated naturally by the geometry. It is the axis normal to the ring and the only direction perpendicular to the local radial Rashba field at every point along the arm. Consequently, we define the spin polarization of the external leads along this geometric normal direction. On the Bloch sphere, the spin trajectory deviates from the poles while traversing the Rashba arm, yet it perfectly returns to the north or south pole at both junctions. As a result, the Rashba-free arm transports purely spin-up or spin-down electrons. We define these special points as vertical alignment, or VA, where the corresponding spin phase evaluates to
\begin{equation}
\Theta_{\rm VA}=\eta(\pi+\theta)=j\pi-\frac{\pi+\theta}{2}\pmod{2\pi},
\label{eq:Theta_VA}
\end{equation}
which depends exclusively on the angular length of the Rashba arm and the parity of $j$. 

Equation~(\ref{eq:vertical}) is a property of the inhomogeneous ring with no counterpart in a homogeneous one. It contains the
asymmetry $\theta$ on the same footing as the coupling. A ring with a given Rashba strength can therefore be brought onto a
spin-conserving point by choosing the length difference of its arms, and a symmetric ring is not the best choice in general.

In Rashba polygons the spin degeneracy points are both spin conserving and purely geometric~\cite{BerciouxFrustagliaGovernale2005,RodriguezFrustaglia2021}. In our ring the two families
are distinct, because at VA the dynamical phase does not vanish. The reason is the curvature of the Rashba arc. The radial
field turns as the electron moves, and in a frame that turns with it the spin feels, besides the Rashba field, an effective
field along $z$ set by the rate of rotation of the frame. The spin then precesses around a tilted axis, and a spin that
starts at a pole keeps a finite average projection on the radial field. This gives
\begin{equation}
\phi_d^{\rm VA}=\pm(\pi+\theta)\,\frac{2\eta(\eta+1)}{(2\eta+1)^2},
\label{eq:phid_VA_main}
\end{equation}
which tends to $\pm(\pi+\theta)/2$ for strong coupling. Unlike in Rashba polygons, the spin-conserving points therefore do not coincide with the zeros of $\phi_d$. On a
straight segment the field does not turn, and a spin that starts perpendicular to it has zero average projection. As the
coupling grows, the residual value of $\phi_d$ at VA saturates while its oscillations become larger, so the zeros of $\phi_d$,
where the phase is purely geometric, move closer to the VA points.

\section{Spin-resolved transmission}
\label{sec:twoterminal}
The ring is coupled to two reservoirs via T junctions that do not act on spin and are characterized by a transparency $\epsilon\in[0,1/2]$~\cite{matrix,geraldine}. The transmission is obtained by summing the probability amplitudes over all possible paths through the ring, where the spin rotation operator $\hat U_{so}$ is applied for each passage through the Rashba arm. Appendix~\ref{app:tmatrix} details this physical path summation and formulates the quantum scattering problem, whose formal solution is evaluated numerically. Indeed, both methodological approaches coincide. Because the amplitude for any arbitrary trajectory is constructed exclusively from $\hat U_{so}$, $\hat U_{so}^\dagger$ and the identity matrix, the total transmission matrix is strictly diagonal in the basis of cyclic states,
\begin{equation}
\hat T=t_1\,|\Theta_1\rangle\langle\Theta_1|+t_2\,|\Theta_2\rangle\langle\Theta_2|,
\label{eq:T_final}
\end{equation}
and in each channel the ring behaves as a spinless AB ring with an extra spin phase $\mp\Theta$, that is, an extra flux
$\mp\Theta\Phi_0/2\pi$. The sign follows from our conventions. In an anticlockwise passage the cyclic state $|\Theta_1\rangle$
picks up $e^{i\Theta}$ from the spin and $e^{-i\varphi_1}$ from the flux, so its effective AB phase is $2\pi\Phi_{AB}/\Phi_0-\Theta$.
We find
\begin{align}
t_{1,2}&=e^{-i\varphi_2}\,\frac{\sin\chi_1+e^{i(2\pi\Phi_{AB}/\Phi_0\mp\Theta)}\sin\chi_2}{d_{1,2}},
\label{eq:t12}\\
\epsilon\,d_{1,2}&=\epsilon\sin\chi+i\Big[(1-\epsilon)\cos\chi-\frac{1-\epsilon-s}{2}\cos(\chi_1-\chi_2)\nonumber\\
&\qquad-\frac{1-\epsilon+s}{2}\cos\Big(2\pi\frac{\Phi_{AB}}{\Phi_0}\mp\Theta\Big)\Big],
\label{eq:d12}
\end{align}
with $\chi=\chi_1+\chi_2$ and $s=\sqrt{1-2\epsilon}$. The prefactor $e^{-i\varphi_2}$, with $\varphi_2$ the AB phase of the
lower arm defined below Eq.~(\ref{eq:kinetic}), is a global phase, so the transmission probabilities depend on the flux only
through the total AB phase $2\pi\Phi_{AB}/\Phi_0$, shifted by $\mp\Theta$. For $\Theta=0$ Eq.~(\ref{eq:t12}) reduces to the transmission of the spinless asymmetric AB ring of Ref.~\cite{geraldine}. The
spin therefore enters the transmission amplitudes in a single way, as a shift $\mp\Theta$ of the AB phase.

Equations~(\ref{eq:T_final}) and (\ref{eq:t12}) have two consequences. The first concerns the total transmission. Summing
over the spins of the leads gives $\sum_{\sigma\sigma'}|\langle\sigma|\hat T|\sigma'\rangle|^2=|t_1|^2+|t_2|^2$, which is the sum
of two spinless patterns shifted in flux by $\pm\Theta\Phi_0/2\pi$, whatever the orientation of the cyclic states. The total
transmission thus depends on the Rashba coupling only through $\Theta$. The second concerns the spin-resolved transmissions.
The total transmission into spin $\sigma$, $\mathcal T_\sigma=\sum_{\sigma'}|\langle\sigma|\hat T|\sigma'\rangle|^2$, is
\begin{equation}
\mathcal T_{\uparrow,\downarrow}=\frac{|t_1|^2+|t_2|^2}{2}\pm\frac{\langle\sigma_z\rangle_{\Theta_1}}{2}\big(|t_1|^2-|t_2|^2\big),
\label{eq:Tspin}
\end{equation}
where $\langle\sigma_z\rangle_{\Theta_1}=-\langle\sigma_z\rangle_{\Theta_2}$ is the spin projection of the cyclic state on the $z$ axis. The difference between the
two spins depends on $\Theta$ and also on the orientation of the cyclic states. At VA, $\langle\sigma_z\rangle_{\Theta_1}=\pm1$,
each spin species of the leads couples to only one of the two shifted patterns, and spin flips vanish. The ring then acts
as a spin filter controlled by the flux. The flux couples only to the orbital motion and yet controls the spin, as found
earlier for rings in inhomogeneous magnetic fields~\cite{FrustagliaHentschelRichter2001}. Away from VA each spin of the leads is a superposition of both channels, spin-flip
transmission appears, and the spin-resolved resonances lose weight.

\section{Charge and spin thermoelectric response in the linear regime}
\label{sec:linear}
A temperature difference allows us to probe how the transmission changes around the Fermi level, so two spin channels with
differently placed resonances respond differently to heating. To describe this we take the left reservoir unpolarized and
hotter by $\Delta T$, and let each spin species $\sigma$ of the right reservoir be biased by its own voltage
$\Delta V_\sigma=\Delta V\pm\Delta V_s/2$. The charge voltage $\Delta V$ is their average and the spin voltage $\Delta V_s$ is
their difference. A spin voltage appears when the drain cannot equilibrate its two spin populations fast enough. If the ring
injects spin-up and spin-down electrons at different rates, the spin-up and spin-down electrons of the drain reach different
electrochemical potentials, and $e\Delta V_s$ is their difference. This spin accumulation is the quantity detected with
ferromagnetic contacts in nonlocal spin valves~\cite{Jedema2001}, and its thermal generation has been demonstrated in metallic
structures~\cite{Slachter2010,BauerSaitohVanWees2012}. It requires a drain whose internal spin relaxation is slow compared with
the injection. The current of spin $\sigma$ into the right lead
is~\cite{ButtikerOnsager}
\begin{align}
I_{R\sigma}=\frac{-e}{h}\int dE\,\Big\{&\sum_{\sigma'}T_{\sigma\sigma'}(E)\,\big[f_{L\sigma'}(E)-f_{R\sigma}(E)\big]\nonumber\\
&+R_{\sigma\bar\sigma}(E)\,\big[f_{R\bar\sigma}(E)-f_{R\sigma}(E)\big]\Big\},
\label{eq:Isigma}
\end{align}
with $T_{\sigma\sigma'}=|\langle\sigma|\hat T|\sigma'\rangle|^2$ and $f_{\alpha\sigma}$ the Fermi functions of the reservoirs.
The second term describes electrons of the drain that enter the ring and come back with their spin reversed, with
probability $R_{\uparrow\downarrow}$. The first term is the spin-resolved Landauer-B\"uttiker current~\cite{Pareek2004}. The second
follows from B\"uttiker's formula~\cite{ButtikerOnsager} when the two spin species of the drain are treated as separate
channels of the same terminal, so that reflection from one into the other counts like transmission between them and therefore contributes to the net spin current. In circuit
theory it is the spin-flip conductance that connects the two spin potentials of a node~\cite{Brataas2000,Hatami2009}. Like the transmission, the reflection back into the drain is
diagonal in the cyclic states, $\hat r=r_1|\Theta_1\rangle\langle\Theta_1|+r_2|\Theta_2\rangle\langle\Theta_2|$. Since
$|\Theta_1\rangle\langle\Theta_1|+|\Theta_2\rangle\langle\Theta_2|=1$, the spin-flip amplitude is
$\langle\downarrow|\hat r|\uparrow\rangle=(r_1-r_2)\langle\downarrow|\Theta_1\rangle\langle\Theta_1|\uparrow\rangle$, and
$R_{\uparrow\downarrow}=\frac14\big(1-\langle\sigma_z\rangle_{\Theta_1}^2\big)|r_1-r_2|^2$. An incoming electron with spin up is a
coherent superposition of the two cyclic states, and it leaves with its spin reversed only if they are reflected with
different amplitudes. The amplitudes $r_{1,2}$ follow from the same scattering calculation as $t_{1,2}$ and share their
denominator,
\begin{equation}
r_{1,2}=-1+\frac{\epsilon\sin\chi-2i(1-\epsilon-s)\sin\chi_1\sin\chi_2}{\epsilon\,d_{1,2}},
\label{eq:r12}
\end{equation}
The numerator does not depend on the spin phase, so $\Theta$ enters $r_{1,2}$ only through $d_{1,2}$, in the same way as it enters
$t_{1,2}$. Like spin-flip transmission, this spin-flip reflection vanishes at VA, where $\langle\sigma_z\rangle_{\Theta_1}=\pm1$.

For small biases the currents are linear in $\Delta T$, $\Delta V$ and $\Delta V_s$, with the coefficients~\cite{SivanImry1986,Butcher1990}
\begin{align}
G_\sigma&=\frac{e^2}{h}\int dE\,\mathcal T_\sigma(E)\Big(-\frac{\partial f}{\partial E}\Big),\nonumber\\
g&=\frac{e^2}{h}\int dE\,R_{\uparrow\downarrow}(E)\Big(-\frac{\partial f}{\partial E}\Big),\nonumber\\
\mathcal L_\sigma&=-\frac{e}{hT}\int dE\,(E-E_F)\,\mathcal T_\sigma(E)\Big(-\frac{\partial f}{\partial E}\Big).
\label{eq:coeffs}
\end{align}
The spin-flip conductance $g$ is to $R_{\uparrow\downarrow}$ what $G_\sigma$ is to $\mathcal T_\sigma$.  It connects the spin-up and
spin-down electrons of the drain through the ring, so a spin accumulation drives through it a spin current even when no charge flows.
Writing $I_\sigma\equiv I_{R\sigma}$, the currents of the two spins into the drain are
\begin{align}
I_\uparrow&=G_\uparrow\Delta V_\uparrow+\mathcal L_\uparrow\Delta T+g\,\Delta V_s,\nonumber\\
I_\downarrow&=G_\downarrow\Delta V_\downarrow+\mathcal L_\downarrow\Delta T-g\,\Delta V_s,
\label{eq:Ilin}
\end{align}
and the charge and spin currents are $I_c=I_\uparrow+I_\downarrow$ and $I_s=I_\uparrow-I_\downarrow$. The thermopower is the charge
voltage generated in an open circuit, $S=-\Delta V/\Delta T=\sum_\sigma\mathcal L_\sigma/\sum_\sigma G_\sigma$ at $I_c=0$ and
$\Delta V_s=0$.

A spin-selective ring also turns a temperature difference into a spin accumulation. When $G_\uparrow\neq G_\downarrow$ or
$\mathcal L_\uparrow\neq\mathcal L_\downarrow$ the heat-driven currents $\mathcal L_\sigma\Delta T$ of the two spins differ. The charge
voltage stops the net charge current, but a net spin current remains, and spins pile up in the drain until the spin voltage
stops it as well. When neither charge nor spin can flow, $I_c=I_s=0$, each spin current of Eq.~(\ref{eq:Ilin}) vanishes. With
$S_\sigma=\mathcal L_\sigma/G_\sigma$ this gives
\begin{equation}
\Delta V_\uparrow+S_\uparrow\Delta T=-\frac{J}{G_\uparrow},\qquad \Delta V_\downarrow+S_\downarrow\Delta T=\frac{J}{G_\downarrow},
\end{equation}
with $J=g\,\Delta V_s$.
The ring carries the current $J$ in through one spin channel and out through the other, and the spin-flip channel closes the
loop. Subtracting the two equations, $\Delta V_s=-(S_\uparrow-S_\downarrow)\Delta T-J/G_{\rm sp}$, where the two spin channels
add as resistances in series,
\begin{equation}
\frac{1}{G_{\rm sp}}=\frac{1}{G_\uparrow}+\frac{1}{G_\downarrow}.
\end{equation}
The spin voltage then defines the spin Seebeck coefficient,
\begin{equation}
S_s=-\frac{\Delta V_s}{\Delta T}\Big|_{I_c=0,\,I_s=0}=\frac{G_{\rm sp}}{G_{\rm sp}+g}\,\big(S_\uparrow-S_\downarrow\big).
\label{eq:Ss}
\end{equation}
This is the equivalent circuit of Fig.~\ref{fig:coordinates}(b). Each spin channel acts as a thermocouple with thermopower
$S_\sigma$, the two thermocouples are connected in series with total conductance $G_{\rm sp}$, and the spin-flip conductance $g$
closes the loop and short-circuits part of the accumulation. Seen from the drain, the device is thus a spin battery with electromotive force $S_s\Delta T$ and internal
conductance $G_s=G_{\rm sp}+g$, which delivers to a load of conductance $G_L$ the power
\begin{equation}
\mathcal P=\frac{(S_s\Delta T)^2G_s^2G_L}{(G_s+G_L)^2}.
\label{eq:power}
\end{equation}
This power is largest for a matched load, $G_L=G_s$. We therefore also use the spin power factor $S_s^2G_s$.

Finally, we quantify the spin selectivity of the ring with the conductance spin polarization
\begin{equation}
P=\frac{G_\uparrow-G_\downarrow}{G_\uparrow+G_\downarrow}.
\end{equation}
It equals $\pm1$ when only one spin channel conducts, which is the regime of an ideal spin filter or spin injector, and it
vanishes when both spins are transmitted equally. A large $|P|$ means that the two spin channels are very different, which is
the precondition for a large $S_s$ in Eq.~(\ref{eq:Ss}).

The Onsager-Casimir relation $\mathcal T_\sigma(\Phi_{AB})=\mathcal T_{\bar\sigma}(-\Phi_{AB})$~\cite{ButtikerOnsager,Bardarson,Jacquod2012}
makes $G$ and $S$ even in the flux and $S_s$ and $P$ odd. We now come to the main consequence of Eq.~(\ref{eq:identity}) for
transport. The charge coefficients $G=G_\uparrow+G_\downarrow$ and $S$ are built from the total transmission, which depends on
the Rashba coupling only through $\Theta$. Any such coefficient $X$ therefore obeys
\begin{equation}
\frac{\partial X}{\partial Q_{so}}=\frac{\partial X}{\partial\Theta}\,\frac{\phi_d}{Q_{so}} .
\label{eq:dXdQ}
\end{equation}
Importantly, the response of the charge transport to the Rashba gate is proportional to the dynamical phase, and it vanishes where
the spin phase is purely geometric. The spin coefficients behave differently. By Eq.~(\ref{eq:Tspin}), $S_s$ and $P$ depend
on the difference $\mathcal T_\uparrow-\mathcal T_\downarrow$, which contains the orientation $\langle\sigma_z\rangle_{\Theta_1}$ of the
cyclic states. This orientation changes with the coupling even where $\Theta$ does not, so the spin coefficients do not obey
Eq.~(\ref{eq:dXdQ}). Where the phase is purely geometric, the charge response is thus frozen while the spin response remains
fully tunable. The geometric phase leaves its mark on the spin signal, and the dynamical phase on the charge signal. This
separation is the thread of the results that follow.

\section{Results}
\label{sec:results}
We now illustrate these findings with a device that is within experimental reach, a ring defined in an InGaAs quantum
well~\cite{Nitta1997,Bergsten2006,Nagasawa2012}. We take an effective mass $m=0.067m_e$, a radius $b=0.70~\mu$m, an asymmetry angle $\theta\simeq0.1\pi$, a Fermi
velocity $v_F=2.5\times10^5$~m/s ($E_F\simeq12$~meV), a junction transparency $\epsilon=0.1$ and a temperature of 125~mK. At fixed
kinetic phases the coefficients depend on the temperature, the Fermi velocity and the circumference only through the ratio
$k_BT(L_1+L_2)/\hbar v_F$. The reason is that an energy $E-E_F$ inside the thermal window, which is of order $k_BT$, changes the
kinetic phases of Eq.~(\ref{eq:kinetic}) by $(E-E_F)L_{1,2}/\hbar v_F$. This ratio is, up to a factor $2\pi$, that of the thermal energy to
the level spacing $2\pi\hbar v_F/(L_1+L_2)$ of the ring. A larger ring gives the same results at a
proportionally lower temperature, which is harder to reach in experiment. The reference Rashba strength is the second
spin-conserving point of this geometry, $\eta=1.33$ [open circle in Fig.~\ref{fig:va}(a) and texture in Fig.~\ref{fig:va}(b)], which corresponds to $\alpha\simeq3$~meV\,nm, a value below those
measured in InGaAs quantum wells~\cite{Nitta1997}. 
The flux and the gate tune the orbital interference, and the Rashba
strength tunes the spin phase. The geometric asymmetry selects the spin-conserving points through Eq.~(\ref{eq:vertical}), but
changing the arm lengths also changes the kinetic phases by many times $2\pi$. We therefore discuss its role separately in
Appendix~\ref{app:asym}, at fixed kinetic phases.

\begin{figure}[t]
\centering
\includegraphics[width=\linewidth]{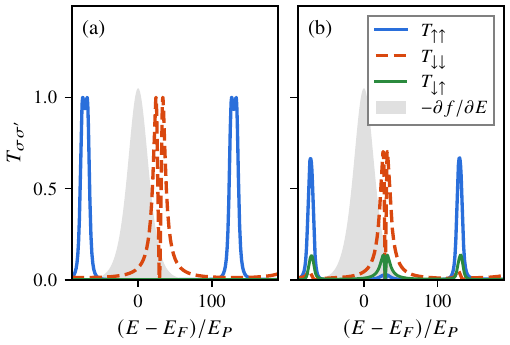}
\caption{Spin-resolved transmission versus energy, in units of $E_P=h^2/[2m(L_1+L_2)^2]$, for $\Phi_{AB}=\Phi_0/4$,
$\epsilon=0.1$, $\theta\simeq0.1\pi$ and $\nu_g=0.759$. The gray area is the thermal window $-\partial f/\partial E$ at
$T=125$~mK (scaled). (a) At a spin-conserving point ($\eta=1.33$). (b) Slightly off this point ($\eta=1.58$).}
\label{fig:transmission}
\end{figure}

We start with the transmission of this device, shown in Fig.~\ref{fig:transmission}. At the spin-conserving point,
Fig.~\ref{fig:transmission}(a), there is no spin-flip transmission, and the $\uparrow$ and $\downarrow$ resonances are shifted
with respect to each other by the spin phase. Only one of them overlaps the thermal window, which is the situation that
favors a large spin thermopower. Slightly off this point, Fig.~\ref{fig:transmission}(b), spin-flip transmission appears and
the spin-conserving resonances lose weight.

\begin{figure*}[t]
\centering
\includegraphics[width=0.95\textwidth]{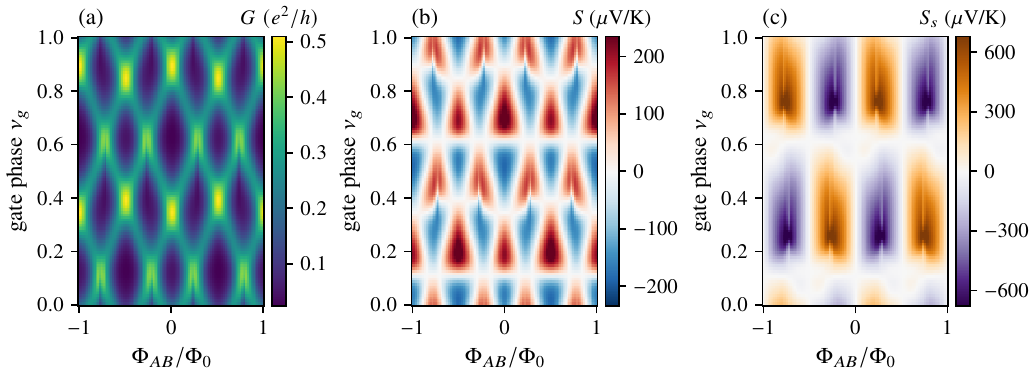}
\caption{(a) Conductance $G=G_\uparrow+G_\downarrow$, (b) thermopower $S$ and (c) spin Seebeck coefficient $S_s$ versus flux and
gate phase at the spin-conserving point $\eta=1.33$, for $\theta\simeq0.1\pi$, $\epsilon=0.1$ and $T=125$~mK. In (b) and (c) white
corresponds to zero, red (orange) to positive and blue (purple) to negative values.}
\label{fig:fluxgate}
\end{figure*}

We next illustrate in Fig.~\ref{fig:fluxgate} the response of the ring at the spin-conserving point as a function of the AB flux
and of the potential of the side gate. The conductance in Fig.~\ref{fig:fluxgate}(a) displays the AB pattern of the asymmetric ring, periodic in flux and
gate phase, with maxima where the two arms interfere constructively. The thermopower in Fig.~\ref{fig:fluxgate}(b) follows
the same pattern. It is even in the flux, as required by the Onsager-Casimir relation, and reaches a few hundred $\mu$V/K
near the conductance minima, where the transmission changes fastest with energy. The spin Seebeck coefficient in Fig.~\ref{fig:fluxgate}(c) is odd in the flux
and changes sign with it. It is largest, close to 1~mV/K, when one spin resonance sits at the Fermi level while the other is
far from it. The positions of these maxima are fixed by the spin phase. Each spin pattern is shifted along the flux axis by
$\pm\Theta_{\rm VA}/2\pi$ flux quanta, which here is about a quarter of a flux quantum (modulo one). This follows from
Eqs.~(\ref{eq:t12}) and (\ref{eq:Tspin}). At VA, $\langle\sigma_z\rangle_{\Theta_1}=\pm1$, and the two spin transmissions are the
spinless transmission $\mathcal T_0$, Eq.~(\ref{eq:t12}) with $\Theta=0$, shifted in flux,
\begin{equation}
\mathcal T_{\uparrow,\downarrow}(E,\Phi_{AB})=\mathcal T_0\Big(E,\Phi_{AB}\mp\frac{\Theta_{\rm VA}}{2\pi}\Phi_0\Big).
\label{eq:Tshift}
\end{equation}
At $\Phi_{AB}=\Theta_{\rm VA}\Phi_0/2\pi$ one spin sees $\mathcal T_0$ at zero flux and the other at $2\Theta_{\rm VA}\Phi_0/2\pi$, which is close
to $\Phi_0/2$ (modulo $\Phi_0$) since $|\Theta_{\rm VA}|$ is close to $\pi/2$ (modulo $\pi$) for a nearly symmetric ring, Eq.~(\ref{eq:Theta_VA}). In the spinless ring
the resonances at zero flux and at half a flux quantum lie at the most different energies, so one spin channel can be
resonant at the Fermi level while the other is far from resonance, and this is where $S_s$ peaks. The flux dependence of the
spin Seebeck coefficient is thus a direct readout of the spin phase, while the gate sets its size through the orbital
interference.

\begin{figure}[t]
\centering
\includegraphics[width=\linewidth]{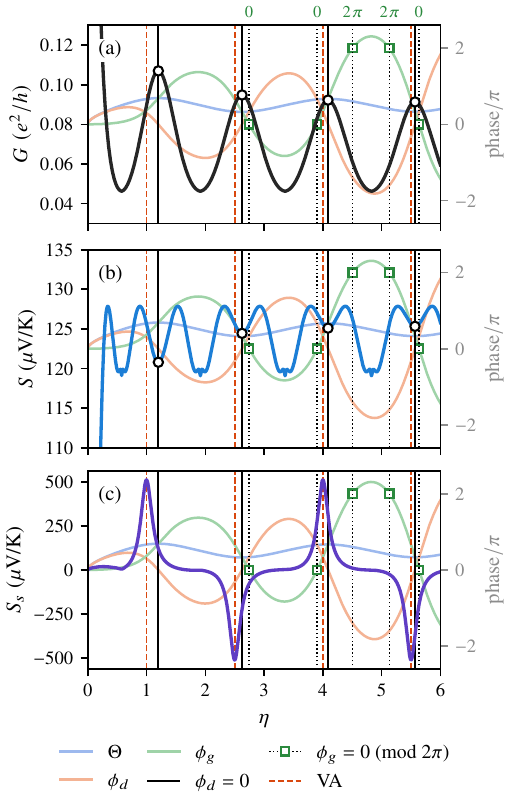}
\caption{Transport versus Rashba strength at fixed kinetic phases, for $\Phi_{AB}=0.75\Phi_0$, $\nu_g=0.58$, $\theta=-\pi/3$,
$\epsilon=0.1$ and $T=125$~mK. (a) Conductance, (b) thermopower and (c) spin Seebeck coefficient (dark curves, left axes).
The spin phase $\Theta$ and its dynamical and geometric parts are shown in light colors (right axes). Vertical solid lines
mark a purely geometric phase ($\phi_d=0$), dotted lines a purely dynamical phase ($\phi_g=0$ mod $2\pi$), and dashed lines
the spin-conserving points. Circles mark $G$ and $S$ at the purely geometric points. Green squares mark $\phi_g$ at the purely
dynamical points, and the labels above (a) give its value there, $0$ or $2\pi$.}
\label{fig:geodyn}
\end{figure}

The tunability of the charge and spin responses by the Rashba strength, which is one of our main findings, is illustrated in
Fig.~\ref{fig:geodyn}. It follows a ring with $\theta=-\pi/3$ ($b\simeq0.48~\mu$m) along the coupling, at fixed flux, gate and kinetic phases.
Figure~\ref{fig:geodyn}(a) shows the conductance, Fig.~\ref{fig:geodyn}(b) the thermopower and Fig.~\ref{fig:geodyn}(c) the
spin Seebeck coefficient, all with the spin phase and its two components in the background. The conductance oscillates
gently with the spin phase and the thermopower stays within a few percent of 0.12~mV/K, while the spin Seebeck coefficient
swings between about $\pm0.5$~mV/K. This behavior follows from the interplay of the spin-phase components, which is clearest at three kinds of points.

(i) \emph{Purely geometric phase.} Where $\phi_d=0$ (vertical solid lines), $\Theta$ is at a maximum or minimum, and by
Eq.~(\ref{eq:dXdQ}) the conductance and the thermopower reach an extremum as functions of the coupling [circles in
Figs.~\ref{fig:geodyn}(a) and \ref{fig:geodyn}(b)]. In Rashba polygons the corresponding points produce conductance plateaus~\cite{RodriguezFrustaglia2021}. Here
there are only extrema, but this is enough to make the charge coefficients insensitive to small fluctuations or
drifts of the coupling, which change them only quadratically because their slope vanishes. The spin response behaves in the opposite way. At these points the cyclic states are close to the $z$
axis, but their orientation still changes with $\eta$, and $S_s$ in Fig.~\ref{fig:geodyn}(c) varies most steeply there. A purely
geometric phase therefore decouples the two responses, and the Rashba gate can scan the spin Seebeck coefficient while the
charge thermopower and the conductance stay fixed. In polygons a vanishing dynamical phase comes with a quantized geometric
phase, because the spin precession must be commensurate with every segment. In the ring there is no such condition, and
$\phi_g$ takes nonuniversal values at these points.

(ii) \emph{Purely dynamical phase.} Where $\phi_g=0$ mod $2\pi$ [dotted lines, with the value of $\phi_g$, $0$ or $2\pi$,
marked by green squares in Fig.~\ref{fig:geodyn}], $\Theta$ is locally proportional to the coupling, as for the AC phase
of a spin that keeps a fixed projection on the field. The charge coefficients then change fastest, and the ring works as an
electrically tunable phase shifter for both spins. Whether spin filtering survives depends on the texture. When
$\phi_g=0$ the cyclic states stay close to $z$ and the polarization remains large, while when $\phi_g=2\pi$ the texture
covers the whole Bloch sphere, spin flips are large and the spin signals collapse.

(iii) \emph{Spin-conserving points.} At VA (dashed lines) the spin phase is given by Eq.~(\ref{eq:Theta_VA}) and the cyclic states are
fixed, so all coefficients take the same values at every VA point of a given parity. These are the points of strongest
spin filtering, with $|P|$ above 0.9, and of largest $|S_s|$ along the cut. Consecutive VA points differ by $\Delta\Theta=\pi$,
which exchanges the two spin patterns, so $S_s$ and $P$ change sign from one VA point to the next while $G$ and $S$ do not.
Between them, spin-flip reflection at the drain reduces $S_s$.

These results suggest a way to access the spin phases in experiment. Measured as a function of the Rashba gate, the
conductance and the thermopower have extrema of two kinds. Those set by $\phi_d=0$ stay at the same coupling when the flux or
the gate is changed, while the others, where $\partial X/\partial\Theta=0$, move with the flux. The fixed extrema locate the
purely geometric points, and between them the slope is proportional to the dynamical phase. The flux dependence gives $\Theta$ itself, and the spin Seebeck coefficient adds the
orientation of the spin texture. The charge and spin thermopowers thus give separate access to the two components of the
spin phase.

\begin{figure}[t]
\centering
\includegraphics[width=\columnwidth]{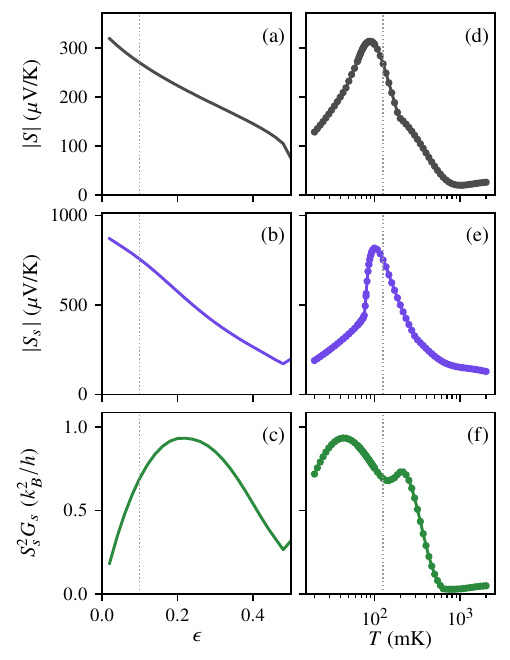}
\caption{Largest values over flux and gate of $|S|$, $|S_s|$ and of the spin power factor $S_s^2G_s$ (in units of $k_B^2/h$), at the
reference spin-conserving point ($\theta\simeq0.1\pi$, $\eta=1.33$). (a)--(c) Versus the junction transparency at $T=125$~mK (left column).
(d)--(f) Versus temperature at $\epsilon=0.1$ (right column). Dotted vertical lines mark $\epsilon=0.1$ and $T=125$~mK, the values used in Figs.~\ref{fig:transmission}--\ref{fig:geodyn}.}
\label{fig:epsT}
\end{figure}
Figure~\ref{fig:epsT} shows how large the response can be made by tuning flux and gate. A less transparent junction
narrows the resonances and increases both thermopowers [Figs.~\ref{fig:epsT}(a) and \ref{fig:epsT}(b)], with $|S_s|$ two to three times larger than
$|S|$ over the whole range. It also reduces the conductance, so the spin power factor is largest at an intermediate transparency,
$\epsilon\simeq0.2$ [Fig.~\ref{fig:epsT}(c)]. As a function of temperature [Fig.~\ref{fig:epsT}(e)], $|S_s|$ is largest near 100~mK, where it approaches
1~mV/K. This maximum relies on one spin channel being almost closed, so it carries little power and is fragile against spin
relaxation. The spin power factor $S_s^2G_s$, which by Eq.~(\ref{eq:power}) fixes the largest power the spin battery can deliver,
$(S_s\Delta T)^2G_s/4$, is a better guide~\cite{Benenti2017}. It stays close to its maximum between about 20 and 250~mK [Fig.~\ref{fig:epsT}(f)]. At higher
temperatures several resonances of both spins enter the thermal window and the response drops, and toward very low
temperatures it decreases because the transmission becomes smooth on the scale of $k_BT$. AB and AC oscillations have been
observed in micrometer-size semiconductor rings in this temperature range~\cite{Konig2006,Bergsten2006,Nagasawa2012}, so the
interference that underlies the spin Seebeck effect should survive in the device considered here.

\section{Conclusions}
\label{sec:conclusions}
We have studied spin and charge thermoelectric transport through an Aharonov-Bohm ring in which only one arm carries
Rashba spin-orbit coupling. The junctions act as field discontinuities, like the vertices of Rashba polygons, and the spin
evolution in the Rashba arm is described by a single bounded spin phase whose dynamical and geometric parts oscillate in
counterphase. This phase enters the transmission as a flux of opposite sign for the two cyclic spin states, so their
interference patterns are shifted and a temperature difference generates a spin voltage. At the spin-conserving points
spin flips vanish and the ring is a spin filter controlled by the flux.

A central result of this work is that the dynamical phase is a logarithmic derivative of the spin phase with respect
to the Rashba coupling. This exact relation connects the two components of the phase with the transport coefficients.
Where the phase is purely geometric, the conductance and the thermopower do not respond to the Rashba gate, while the
spin Seebeck coefficient remains highly tunable. Where it is purely dynamical, the charge response follows the coupling.

For a realistic semiconductor ring at about 100~mK the spin Seebeck coefficient approaches 1~mV/K, with spin polarizations
above 90\%. The spin response is odd in the flux and is controlled by the Rashba coupling and by the geometric asymmetry,
which selects the couplings at which spin flips vanish. Since the spin phase does not depend on energy, the description in
terms of $\Theta$ also holds for multichannel rings, although averaging over channels reduces the polarization.
The spin
Seebeck effect in inhomogeneous Aharonov-Bohm-Casher rings is therefore both a resource for spin caloritronics and a
thermoelectric probe of geometric spin phases.

\begin{acknowledgments}
\sloppy S.A. acknowledges the support of the SURF@IFISC 2024 fellowship program. R.L. acknowledges support by the Spanish State Research Agency (No. MCIN/AEI/\allowbreak 10.13039/\allowbreak 501100011033) and FEDER (UE) under Grants No. PID2020-117347GB-I00 and No. PID2023-151975NB-I00 and Mar\'{\i}a de Maeztu Project No. CEX2021-001164-M. M.M. acknowledges the support from CSIC/IUCRAN2022 under Grant No. UCRAN20029. D.F. acknowledges support by the Spanish State Research Agency (No. MCIN/AEI/\allowbreak 10.13039/\allowbreak 501100011033) and FEDER (UE) under Grants No. PID2021-127250NB-I00 and No. PID2025-173936NB-I00.
\end{acknowledgments}

\appendix
\onecolumngrid
\section{Spin-evolution operator}
\label{app:uso}
The Rashba parameter satisfies $Q_{so}/2=\sqrt{\eta(\eta+1)}$, and the tilt angle of the local spin states is given by
$\cos\xi=1/(1+2\eta)$ and $\sin\xi=2\sqrt{\eta(1+\eta)}/(1+2\eta)$. With the spinors of Eq.~(\ref{eq:RashbaSpinors}), the
evolution from $0$ to $\phi$ is
$\hat U_{so}(\phi)={\rm diag}(1,e^{i\phi})\,\mathcal R_\xi\,{\rm diag}(e^{i\eta \phi},e^{-i(\eta+1)\phi})\,\mathcal R_\xi^\dagger$,
where $\mathcal R_\xi$ is the real rotation with columns $(\cos\frac\xi2,-\sin\frac\xi2)^T$ and $(\sin\frac\xi2,\cos\frac\xi2)^T$.
Its generator is
\begin{equation}
i(\partial_\phi\hat U_{so})\hat U_{so}^\dagger=-\tfrac12(1-\sigma_z)-{\rm diag}(1,e^{i\phi})\,\mathcal R_\xi\Big[-\tfrac12+\big(\eta+\tfrac12\big)\sigma_z\Big]\mathcal R_\xi^\dagger\,{\rm diag}(1,e^{-i\phi}).
\end{equation}
Since $(\eta+\frac12)\cos\xi=\frac12$ and $(\eta+\frac12)\sin\xi=Q_{so}/2$, the terms proportional to $\sigma_z$ and to the identity
cancel and the generator reduces to $(Q_{so}/2)\sigma_r(\phi)$, which is Eq.~(\ref{eq:spin_eom}).

We write $a=\pi+\theta$ for the angular length of the Rashba arm and $\hat U_{so}\equiv\hat U_{so}(a)$. Then $\det\hat U_{so}=1$ and
\begin{equation}
\hat U_{so}=\cos\Theta\,\mathds{1}+i\begin{pmatrix}A& -B\,e^{-ia/2}\\ -B\,e^{ia/2}&-A\end{pmatrix},
\end{equation}
with
\begin{subequations}
\label{eq:Theta}
\begin{align}
\cos\Theta&=\cos^2\tfrac{\xi}{2}\cos(\eta a)+\sin^2\tfrac{\xi}{2}\cos[(\eta+1)a],\\
A&=\cos^2\tfrac{\xi}{2}\sin(\eta a)-\sin^2\tfrac{\xi}{2}\sin[(\eta+1)a],\\
B&=\sin\xi\,\sin\!\Big[\big(\eta+\tfrac12\big)a\Big].
\end{align}
\end{subequations}
Unitarity gives $\cos^2\Theta+A^2+B^2=1$, so $\sin\Theta=\sqrt{A^2+B^2}$. The cyclic states are
\begin{equation}
|\Theta_1\rangle=\frac{1}{\sqrt{2\sin\Theta\,(\sin\Theta+A)}}\begin{pmatrix}\sin\Theta+A\\ -B\,e^{ia/2}\end{pmatrix},\qquad
|\Theta_2\rangle=\frac{1}{\sqrt{2\sin\Theta\,(\sin\Theta+A)}}\begin{pmatrix}B\,e^{-ia/2}\\ \sin\Theta+A\end{pmatrix},
\label{eq:Theta_vectors}
\end{equation}
and their spin projection on the $z$ axis is $\langle\sigma_z\rangle_{\Theta_{1,2}}=\pm A/\sin\Theta$. The spin-flip amplitude
is $\langle\downarrow|\hat U_{so}|\uparrow\rangle=-iB\,e^{ia/2}$, which vanishes under the condition of Eq.~(\ref{eq:vertical}).
These expressions were checked against a numerical diagonalization of Eq.~(\ref{eq:Uso_phi}).

\section{Dynamical phase and the Hellmann-Feynman identity}
\label{app:dynphase}
The dynamical phase of Eq.~(\ref{eq:dynphase}) is $\phi_d=-(Q_{so}/2)\langle\hat n_r\rangle$, where
$\langle\hat n_r\rangle=\int_0^{a}d\phi\,\langle\Theta_1(\phi)|\sigma_r|\Theta_1(\phi)\rangle$ is the radial spin projection of the
cyclic state integrated along the arm. Expanding the cyclic state in the local basis,
$|\Theta_1(\phi)\rangle=\langle u^{(1)}_{0}|\Theta_1\rangle e^{i\eta\phi}|u^{(1)}_{\phi}\rangle+\langle u^{(2)}_{0}|\Theta_1\rangle e^{-i(\eta+1)\phi}|u^{(2)}_{\phi}\rangle$,
the integrand splits into a constant part and an interference part,
\begin{equation}
\langle\Theta_1(\phi)|\sigma_r|\Theta_1(\phi)\rangle=-(w_1-w_2)\sin\xi+I_{\rm dyn}(\phi),
\end{equation}
where we used $\langle\sigma_r\rangle_{u^{(1,2)}}=\mp\sin\xi$. The weights of the two local states are
\begin{equation}
w_{1,2}=|\langle u^{(1,2)}_{0}|\Theta_1\rangle|^2=\frac12\pm\frac{A\cos\xi+B\sin\xi\cos(a/2)}{2\sin\Theta},
\end{equation}
and the interference term, which oscillates with the relative phase $e^{i(2\eta+1)\phi}$ of the two local states, is
\begin{equation}
I_{\rm dyn}(\phi)=\frac{\cos\xi}{\sin\Theta}\Big[\Big(A\sin\xi-B\cos\xi\cos\tfrac a2\Big)\cos[(2\eta+1)\phi]-B\sin\tfrac a2\sin[(2\eta+1)\phi]\Big].
\end{equation}
Integrating over $\phi\in[0,a]$ we obtain
\begin{align}
\langle\hat n_r\rangle=&-a\,\frac{A\sin\xi\cos\xi+B\sin^2\xi\cos\frac{a}{2}}{\sin\Theta}
\nonumber\\
&\quad+\frac{\cos\xi}{(2\eta+1)\sin\Theta}\Big[\Big(A\sin\xi-B\cos\xi\cos\tfrac{a}{2}\Big)\sin[(2\eta+1)a]
+B\sin\tfrac{a}{2}\big(\cos[(2\eta+1)a]-1\big)\Big].
\label{eq:nr_closed}
\end{align}
The first term grows with the length of the arm and the second one oscillates. At vertical alignment $B=0$,
$A/\sin\Theta=\pm1$ and $\sin[(2\eta+1)a]=0$, so only the first term survives and
\begin{equation}
\phi_d^{\rm VA}=\pm(\pi+\theta)\,\frac{2\eta(\eta+1)}{(2\eta+1)^2},
\label{eq:phid_VA}
\end{equation}
which tends to $\pm(\pi+\theta)/2$ for strong coupling. This residual value comes from the curvature of the Rashba arc,
since in the frame that rotates with the radial field the spin also feels a field along $z$.

To prove Eq.~(\ref{eq:identity}) we write $\hat U_{so}=\mathcal P\exp[-i\lambda\int_0^a\sigma_r(\phi)d\phi]$, with $\lambda=Q_{so}/2$
and $\mathcal P$ the ordering in $\phi$, and denote by $\hat U(\phi_2,\phi_1)$ the evolution between two points of the arm. Then
$\partial_\lambda\hat U_{so}=-i\int_0^a d\phi\,\hat U(a,\phi)\,\sigma_r(\phi)\,\hat U(\phi,0)$. Differentiating
$\hat U_{so}|\Theta_1\rangle=e^{i\Theta}|\Theta_1\rangle$ and projecting on $\langle\Theta_1|$ gives
$i\,e^{i\Theta}\partial_\lambda\Theta=\langle\Theta_1|\partial_\lambda\hat U_{so}|\Theta_1\rangle$. Using
$\langle\Theta_1|\hat U(a,\phi)=e^{i\Theta}\langle\Theta_1|\hat U(\phi,0)^\dagger$ we find
$\partial_\lambda\Theta=-\langle\hat n_r\rangle$, and therefore $Q_{so}\partial_{Q_{so}}\Theta=\lambda\,\partial_\lambda\Theta
=-(Q_{so}/2)\langle\hat n_r\rangle=\phi_d$. This is the Hellmann-Feynman theorem for the quasienergies of a periodic
evolution~\cite{Sambe1973}, with $\phi$ in the role of time. The argument only uses that the coupling multiplies the whole
generator, so it holds for any cyclic spin evolution of this type, adiabatic or not. Since
$Q_{so}\,\partial_{Q_{so}}\Theta=\partial\Theta/\partial\ln|Q_{so}|$, this is the statement of Eq.~(\ref{eq:identity}) that the
dynamical phase is a logarithmic derivative of the spin phase with respect to the Rashba coupling. We write $|Q_{so}|$ because
$Q_{so}$ changes sign when the Rashba field is reversed. In the flat ring considered here the reversal $\sigma_r\to-\sigma_r$ is
undone by a rotation of the spin by $\pi$ about the $z$ axis, so $\hat U_{so}(-Q_{so})=\sigma_z\hat U_{so}(Q_{so})\sigma_z$ and
$\Theta$ does not change. This symmetry is broken in curved two-dimensional electron gases~\cite{Rodriguez2025}.

\section{Transmission of the ring}
\label{app:tmatrix}
\textit{Scattering formalism.} In the leads the wave function is a superposition of plane waves $e^{\pm ik_xx}$ and
$e^{\pm ik_xx'}$, with coordinates $x$ and $x'$ that vanish at the left and right junctions. In the upper arm it is expanded in
the local eigenmodes,
\begin{equation}
\psi_{L_1}=\sum_{\mu=1,2}\big(c_\mu e^{ik_1\phi}+c_{\mu+2} e^{-ik_1\phi}\big)
e^{-i(\Phi_{AB}/\Phi_0)\phi}\,e^{i\Phi^{(\mu)}_{\rm AC}\phi/2\pi}\,u^{(\mu)}(\phi),
\end{equation}
with $k_1=\chi_1/(\pi+\theta)$. In the lower arm only the AB phase is present,
$\psi_{L_2}=e^{-i(\Phi_{AB}/\Phi_0)\phi}\sum_{\sigma}\sum_{p=\pm}c_{\sigma p}\,e^{ipk_2\phi}u_\sigma$, with $k_2=\chi_2/(\pi-\theta)$,
$u_{\uparrow,\downarrow}$ the $S_z$ eigenstates and $p=\pm$ the sense of propagation. The junctions do not act on spin, and both
spin components are scattered by the same matrix~\cite{matrix,geraldine}
\begin{equation}
M=\begin{pmatrix}-\sqrt{1-2\epsilon}&\sqrt\epsilon&\sqrt\epsilon\\ \sqrt\epsilon&\beta_-&\beta_+\\ \sqrt\epsilon&\beta_+&\beta_-\end{pmatrix},
\qquad \beta_\pm=\tfrac12\big(\sqrt{1-2\epsilon}\pm1\big),
\label{eq:Smatrix}
\end{equation}
where rows and columns refer to the lead, the upper arm and the lower arm. The left junction sits at $\phi=\pi+\theta$ for
both arms, and the right junction at $\phi=0$ for the upper arm and at $\phi=2\pi$ for the lower one. The matching conditions
give an $8\times8$ linear system for each incoming spin, whose solution gives $t_{\sigma\sigma'}$ and $r_{\sigma\sigma'}$.

\textit{Path sum.} Following Haack and Giazotto~\cite{geraldine,Nazarov2009}, we write the transmission as a $2\times2$ matrix in spin space,
$\hat T=\sqrt\epsilon\,(\hat T_u+\hat T_d)$, where $\hat T_u$ ($\hat T_d$) collects all paths that reach the right junction through the
upper (lower) arm. A passage through the upper arm from left to right gives the factor $e^{i(\chi_1+\varphi_1)}\hat U_{so}^\dagger$ and
one through the lower arm gives $e^{i(\chi_2-\varphi_2)}$. From right to left the factors are $e^{i(\chi_1-\varphi_1)}\hat U_{so}$ and
$e^{i(\chi_2+\varphi_2)}$. Summing all paths gives
\begin{subequations}
\label{eq:TuTd}
\begin{align}
\hat T_u&=\sqrt{\epsilon}\,e^{i(\chi_1+\varphi_1)}\hat U_{so}^\dagger
+e^{2i\chi_1}\Big[\beta_-^2\,\hat T_u-\frac{\epsilon}{2}\,\hat T_d\Big]
+e^{i(\chi_1+\chi_2)}e^{i(\varphi_1+\varphi_2)}\hat U_{so}^\dagger\Big[\beta_+^2\,\hat T_u-\frac{\epsilon}{2}\,\hat T_d\Big],\\
\hat T_d&=\sqrt{\epsilon}\,e^{i(\chi_2-\varphi_2)}
+e^{2i\chi_2}\Big[\beta_-^2\,\hat T_d-\frac{\epsilon}{2}\,\hat T_u\Big]
+e^{i(\chi_1+\chi_2)}e^{-i(\varphi_1+\varphi_2)}\hat U_{so}\Big[\beta_+^2\,\hat T_d-\frac{\epsilon}{2}\,\hat T_u\Big],
\end{align}
\end{subequations}
with $\beta_\mp^2=(1-\epsilon\mp\sqrt{1-2\epsilon})/2$ and $\beta_+\beta_-=-\epsilon/2$. The terms with $e^{2i\chi_{1,2}}$ describe a
return through the same arm, in which the AB and spin phases cancel, and those with $e^{i(\chi_1+\chi_2)}$ a full loop, which
encloses the flux and carries the spin rotation. Since $\hat T_u$ and $\hat T_d$ are built only from $\hat U_{so}$,
$\hat U_{so}^\dagger$ and the identity, they are diagonal in the cyclic basis. In each channel $\hat U_{so}$ is replaced by
$e^{\pm i\Theta}$, and with $p_u=e^{i(\chi_1+\varphi_1\mp\Theta)}$, $q_u=e^{i(\chi_1-\varphi_1\pm\Theta)}$, $p_d=e^{i(\chi_2-\varphi_2)}$,
$q_d=e^{i(\chi_2+\varphi_2)}$ and $\varrho=\sqrt{1-2\epsilon}$ the solution is
\begin{equation}
t_{1,2}=\frac{-4\epsilon\,(p_up_dq_u+p_up_dq_d-p_u-p_d)}{4+4\varrho^2p_up_dq_uq_d-(1-\varrho)^2(p_uq_u+p_dq_d)-(1+\varrho)^2(p_uq_d+p_dq_u)},
\end{equation}
which gives Eq.~(\ref{eq:t12}). The two methods agree to machine precision, and the reflection amplitudes $r_{1,2}$ follow in
the same way.

\section{Geometric asymmetry}
\label{app:asym}
\begin{figure}[h]
\centering
\includegraphics[width=0.9\textwidth]{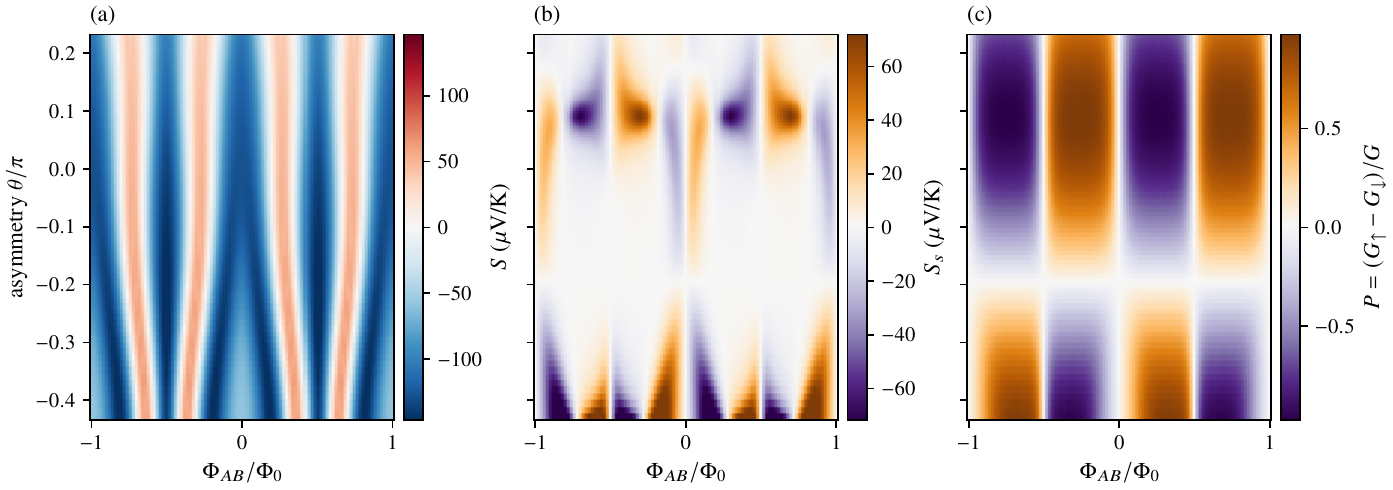}
\caption{(a) $S$, (b) $S_s$ and (c) conductance spin polarization versus flux and asymmetry angle $\theta$, at fixed $\eta=1.33$
and fixed kinetic phases at the Fermi level (those of the reference device, with $\nu_g=0.58$), for $\epsilon=0.1$ and
$T=125$~mK.}
\label{fig:asymmetry}
\end{figure}
Changing the length difference of the arms changes the kinetic phases very quickly, which hides the role of the asymmetry.
In Fig.~\ref{fig:asymmetry} we therefore keep the kinetic phases at the Fermi level fixed, as can be done by readjusting the
gate and the electron density, and vary only $\theta$. The asymmetry then acts through the spin phase and through the
spin-flip amplitude. The polarization is close to $\pm1$ near the two values of $\theta$ that satisfy Eq.~(\ref{eq:vertical})
at this coupling, and it changes sign along $\theta$ near the point where the spin-flip probability is largest. The spin
Seebeck coefficient follows the same pattern but stays small, because the gate is not tuned to its optimum. The asymmetry
is therefore best used to place the device on a spin-conserving point, while flux and gate set the size of the response.

\section{Numerical implementation}
\label{app:numerics}
All results were obtained with a Python implementation that solves the $8\times8$ matching problem, evaluates
Eq.~(\ref{eq:t12}), and computes the linear-response coefficients by integrating over an energy window of $\pm12k_BT$. Both
routes to the transmission agree to machine precision and satisfy unitarity, including the spin-flip reflection. The largest
values in Fig.~\ref{fig:epsT} were found on a grid in flux and gate phase, refined by local optimization.

\twocolumngrid

\end{document}